\documentclass{article}

\usepackage[preprint]{neurips_2026}

\usepackage[utf8]{inputenc}
\usepackage[T1]{fontenc}
\usepackage{hyperref}
\usepackage{url}
\usepackage{booktabs}
\usepackage{amsfonts}
\usepackage{nicefrac}
\usepackage{microtype}
\usepackage{xcolor}
\usepackage{graphicx}
\usepackage{float}

\usepackage[most]{tcolorbox}
\usepackage{listings}

\newtcblisting{promptbox}{
  listing only,
  breakable,
  colback=gray!4,
  colframe=gray!50,
  boxrule=0.5pt,
  arc=2pt,
  left=6pt,
  right=6pt,
  top=6pt,
  bottom=6pt,
  listing options={
    basicstyle=\ttfamily\small,
    breaklines=true,
    columns=fullflexible,
    keepspaces=true,
    showstringspaces=false
  }
}

\title{Coral: Closed-Loop Observability and Reasoning for Layout Optimization in Enterprise Web Journeys}

\author{%
  Michal Buczek$^{1}$\thanks{Equal Contribution. This work was completed at Royal Bank of Canada as part of the RBC Amplify program.} \quad Sachi Sisodia$^{2*}$ \quad Sharlize De Guzman-Ganuelas$^{2*}$ \\ \quad \textbf{Stephanie Li}$^{2*}$ \quad \textbf{Heitor R. Guimarães}$^{3}$\thanks{Correspondence to: \texttt{heitor.guimaraes@rbc.com}}\\
  University of Toronto$^1$ \quad Western University$^2$ \quad $^3$Royal Bank of Canada \\
}

\begin{document}

\maketitle

\begin{abstract}
Enterprise digital journeys like account-opening flows suffer from high abandonment rates that are difficult to diagnose without tailored observability data and cross-team coordination. We present \emph{Coral}, a system that observes customer interactions and proposes interface improvements without requiring application teams to instrument their code. Coral combines zero-code browser telemetry with LLM-driven analysis to identify user friction points, visualize digital flows, and generate UI optimization recommendations that maintain brand conformance. We evaluate our system on an account-opening flow using blinded LLM-based pairwise comparisons of the generated redesigns and their corresponding baseline pages. Our evaluation shows that Coral's redesigned pages achieve 5.38\% higher aggregate evaluation scores than the baseline across criteria related to clarity, reduced friction, and visual appeal. These results provide initial evidence that Coral can generate promising interface recommendations from user interaction data, establishing a foundation for scaling Coral across enterprise digital journeys.
\end{abstract}

\section{Introduction}

Digital account-opening flows at large financial institutions are high-value, high-friction multi-step processes in which users may abandon their journey for a variety of reasons, including usability issues, application errors, latency, or unclear interface design. Understanding where and why these failures occur is important for improving the user experience, but obtaining this information remains challenging in large-scale enterprise settings~\citep{komandla2018enhancing, komandla2019ai}.

Conventional web analytics typically relies on application-specific instrumentation, in which developers explicitly define and maintain the events required for subsequent analysis. While effective for predefined metrics, this approach introduces engineering overhead and limits analysis to interactions anticipated when the instrumentation was designed. Moreover, relevant evidence is often distributed across multiple sources, such as interaction events, application errors, network activity, and the visual state of the interface, making exploratory analysis difficult.

We present \emph{Coral}, a front-end observability platform designed to collect and analyze these signals with minimal application-specific instrumentation. Coral combines two complementary components. First, a browser-based SDK automatically captures interaction events, page timings, application errors, and network telemetry. Second, a replay-based pipeline captures page-level visual and structural context through screenshots and corresponding Document Object Model (DOM) representations. Together, these signals provide both behavioral telemetry and contextual information about the interface observed by the user.

Our main contribution is \emph{CoralAI}, an agentic analysis system that enables users to investigate web journeys through natural-language queries. CoralAI uses tool calling to retrieve and combine information from the collected telemetry and page representations, allowing it to reason across multiple signals associated with a user journey. For example, an increase in time spent on a page together with an elevated abandonment rate can trigger further inspection of errors, network activity, and interface state. Based on this evidence, the system can surface plausible explanations for observed behavior and propose candidate interface changes.

By combining automatic front-end observability with an agentic analysis layer, Coral aims to reduce the gap between telemetry collection and actionable analysis, enabling users to investigate behavioral patterns without requiring new application-specific instrumentation for each analytical question.

\section{Related Work}

Existing session replay and heat-mapping tools, such as FullStory~\citep{fullstory} and Hotjar~\citep{hotjar}, provide visibility into user behavior with minimal instrumentation. However, their analysis typically requires practitioners to review recordings and iteratively form hypotheses about user experience issues. In contrast, Coral integrates language models to transform telemetry and application metrics into contextual recommendations, reducing the manual effort required to interpret user behavior.

Beyond general analytics, recent work has explored UI optimization through data-driven personalization. \cite{zhou2019ui} propose an optimization strategy that designs UI layouts tailored to user personas derived from aggregated website data. Coral builds upon this foundation by extending the analysis to individual user journey flows within web applications. Rather than optimizing a general application interface, Coral analyzes metrics and user behavior within specific workflows, such as account opening, to identify potential bottlenecks and generate targeted UI recommendations. This flow-centric approach supports continuous, metric-informed analysis of user journeys.

More technically, \cite{duan2020optimizing} demonstrate how gradient-based optimization can systematically explore UI layout configurations to identify improved designs. While their approach focuses on design principles and layout geometry, Coral operates at a higher level of semantic analysis by connecting UI elements and design choices with observed user outcomes, while adhering to predefined design principles and interface constraints. This helps ensure that UI recommendations remain consistent with existing application standards rather than proposing arbitrary layout modifications. For instance, Coral can identify correlations between user behavior anomalies and interface characteristics and subsequently propose UI modifications that may address the observed issue. By grounding UI recommendations in both user metrics and contextual information, Coral complements geometric layout optimization with an analysis of user behavior within specific application flows.

\section{Our Method}

\begin{figure}[ht!]
\centering
\includegraphics[width=\textwidth]{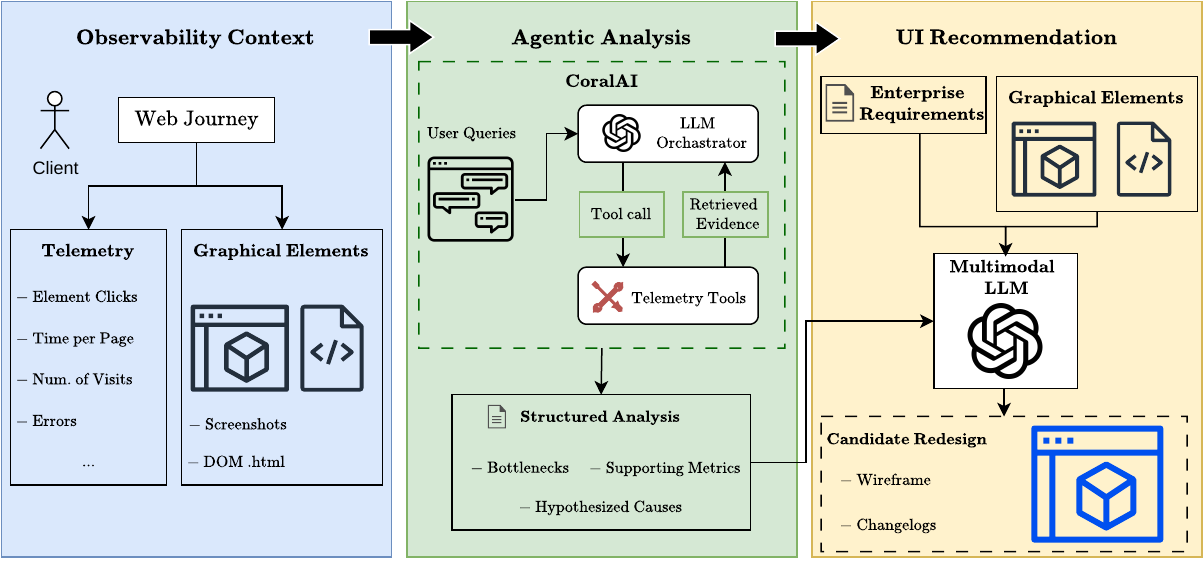}
\caption{Overview of the Coral pipeline, from client-journey analysis to candidate wireframe redesign generation.}
\label{fig:user_flow}
\end{figure}

In this section, we describe Coral, an agent-driven system for analyzing user journeys and generating candidate UI redesigns. As illustrated in Figure~\ref{fig:user_flow}, Coral first analyzes telemetry across the pages of a user flow to identify potential bottlenecks and produce evidence-grounded hypotheses. Pages selected during this analysis are then passed to a multimodal generation process that combines the analysis results with the existing page state and design constraints to generate candidate wireframes.

\subsection{Supporting context: telemetry and page capture}

CoralAI relies on user-interaction telemetry and page-state representations for context. A lightweight SDK built on OpenTelemetry~\citep{opentelemetry} collects signals such as element clicks, time spent per page, page visits, errors, and navigation events without requiring application-specific instrumentation. These signals provide quantitative information about user behavior throughout the flow.

To complement this telemetry, Coral captures a screenshot and DOM snapshot for each page in the journey using a replay-based pipeline. Page capture is performed separately from AI reasoning, allowing the stored page state to be reused across multiple analysis cycles rather than requiring the agent to repeatedly navigate the application. The screenshot provides visual context, while the DOM captures the interface's underlying structure and content.

\subsection{Agentic flow analysis}

In this stage, the flow analysis is performed by CoralAI, a conversational agent implemented using LangChain's tool-calling framework. Rather than relying on a single prompt-response interaction, CoralAI follows an iterative evidence-gathering process in which the language model can invoke metric tools, inspect their results, and request additional information before producing its final output.

When a user requests an analysis of a flow, the agent receives a structured system prompt defining its analytical role, available tools, and expected output. The model selects and invokes tools to retrieve telemetry associated with the pages in the flow. Retrieved observations are returned to the model context, allowing subsequent tool calls to depend on previously collected evidence. This process continues until the model produces a final structured assessment.

The resulting output contains the identified page-level bottlenecks, supporting metrics, severity estimates, and hypothesized explanations, together with potential recommendations. Importantly, it also specifies which pages should be considered for wireframe generation and provides the corresponding rationale and metric context. This structured interface connects the agentic analysis stage directly to the subsequent generation stage and grounds the redesign request in the evidence retrieved by the agent. Additional implementation details of the LangChain orchestrator are provided as architecture diagrams in the Appendix~\ref{sec:appendix_a}.

\subsection{Evidence-conditioned wireframe generation}

\begin{figure}[ht!]
\centering
\includegraphics[width=0.9\textwidth]{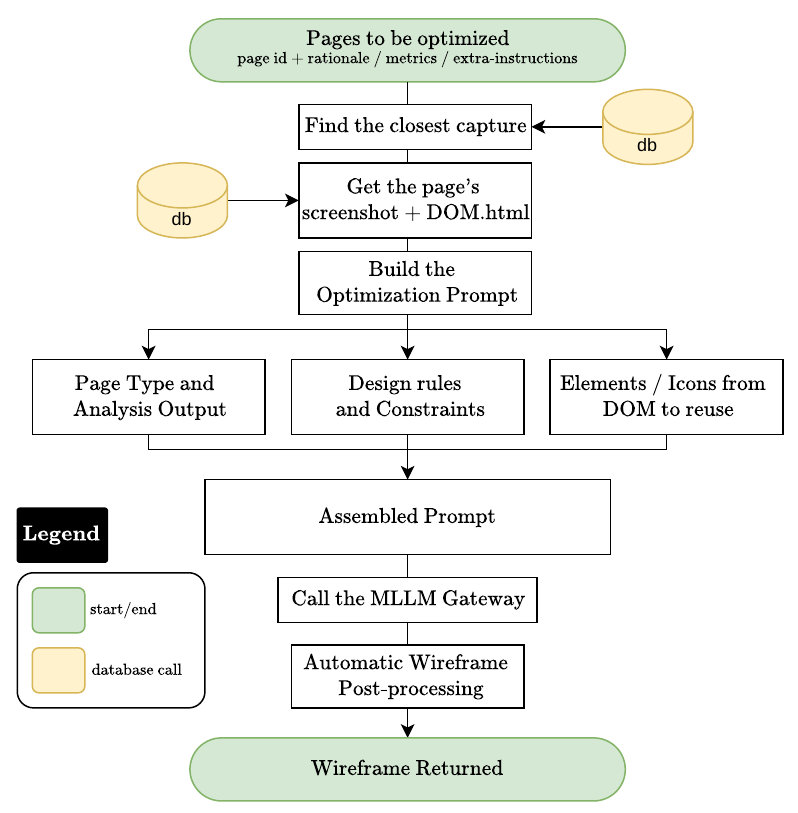}
\caption{Wireframe-generation pipeline. For each page selected for redesign, Coral retrieves the corresponding screenshot and DOM representation, combines them with the analysis output and design constraints, and assembles the multimodal prompt used to generate and post-process the candidate wireframe.}
\label{fig:wireframe_pipeline}
\end{figure}

For each page selected by CoralAI, a multimodal language model generates a candidate wireframe. The generation process is conditioned not only on the original page, but also on the evidence and rationale produced during flow analysis. Figure~\ref{fig:wireframe_pipeline} summarizes this process.

The model receives three main types of context. First, the captured DOM and screenshot provide complementary structural and visual representations of the existing page. Second, the analysis output provides the behavioral context that motivated the proposed redesign, including the identified bottleneck and supporting metrics. Third, design-system constraints are included to keep the generation consistent with the application's visual conventions.

The model generates a self-contained HTML representation of the candidate redesign together with a changelog describing the proposed modifications and their rationale. A low generation temperature is used to reduce output variability. Further details on prompt construction, design-token extraction, and output formatting are provided in the Experiments section.

\subsection{Output constraints and guardrails}

Coral constrains model outputs at both stages of the pipeline. During flow analysis, telemetry is accessed through structured tools, grounding the agent's assessment in retrieved user-interaction metrics. The final analysis must also satisfy a predefined JSON schema, enabling deterministic validation and downstream processing.


For wireframe generation, prompt-level design constraints are complemented by deterministic post-processing for properties that should not be left to model discretion, such as predefined visual assets and formatting requirements. These mechanisms do not eliminate model errors, but reduce unsupported outputs and constrain generated proposals to remain consistent with the information and interface specifications provided to the system. 

To support reviewability, each generated wireframe is accompanied by a changelog describing the proposed modifications and the rationale behind them. This provides users with both the visual recommendation and a structured explanation of the changes, making it easier to inspect individual proposals before they are adopted.

\section{Experiments}

\subsection{Evaluation Setup}

The evaluation compared two versions of each page in the user flow: the current baseline pages and their corresponding Coral-generated redesigns. We used a consistent scoring process across the full flow and repeated the evaluation to assess whether the results remained stable across runs.

For this purpose, we adopted an LLM-as-a-judge setup with blinded A/B comparisons. The evaluation included 10 matched page pairs, and we evaluated the full set across 10 repeated runs, resulting in 100 pairwise judgments. For each comparison, the evaluator received the two designs as Page A and Page B without labels identifying either page as the original or redesigned version. We used the same prompt and evaluation criteria for all comparisons. The evaluation prompt is shown in Figure~\ref{fig:eval_prompt}. 

\begin{figure}[ht!]
\centering
\begin{promptbox}
You are an objective evaluator comparing two page designs from a
digital user flow. Your goal is to determine which page is more
effective as a step within a funnel based on the criteria below.

Criteria: {criteria_block}

Instructions:
- Evaluate Page A and Page B independently against each criterion.
- Judge each page as one step in a larger flow, not as a standalone
  landing page.
- Prioritize clean presentation, ease of understanding, visual appeal,
  and low friction to continue.
- Score each page per criterion on a scale of 1-10. 1 being poor and
  10 being excellent.
- Select the winner based on total score.
- Do not favor either page. Be critical and impartial.
- Use only the provided page content.

Respond with valid JSON in this exact format:
{
  "page_a": {
    "scores": {"<criterion>": <score>, ...},
    "total": <sum>,
    "notes": "<brief observations>"
  },
  "page_b": {
    "scores": {"<criterion>": <score>, ...},
    "total": <sum>,
    "notes": "<brief observations>"
  },
  "winner": "page_a" | "page_b" | "tie",
  "reasoning": "<explain why the winner was selected>"
}
\end{promptbox}
\caption{Prompt used for the blinded LLM-based pairwise evaluation.}
\label{fig:eval_prompt}
\end{figure}

\subsection{Figures-of-Merit}

Each page was scored from 1 to 10, with 1 representing poor and 10 representing excellent performance, according to six criteria: (i) purpose clarity and ease of understanding, (ii) visual cleanliness and organization, (iii) visual appeal and polish, (iv) primary-action clarity and forward momentum, (v) friction and effort required to continue, and (vi) input clarity and interaction ease.

For each pair, the evaluator produced criterion-level scores, a total score for each page, a preferred design (\texttt{page\_a}, \texttt{page\_b}, or \texttt{tie}), and brief observations supporting the assessment.

\subsection{Results}

Across the 10 evaluation runs, the Coral-generated pages achieved a higher aggregate score than the baseline pages. As shown in Table~\ref{tab:mean_scores}, Coral obtained a mean total score of $473.8 \pm 2.75$, compared with $449.6 \pm 6.05$ for the baseline. The corresponding mean score margin was 24.2 points, with margins ranging from 8 to 34 points across runs, a $5.38\%$ higher aggregate score over the baseline.

\begin{table}[ht!]
\centering
\caption{Mean total score across evaluation runs.}
\label{tab:mean_scores}
\begin{tabular}{@{}lc@{}}
\toprule
\textbf{Variant} & \textbf{Mean Total Score} \\
\midrule
Coral & $473.8 \pm 2.75$ \\
Baseline & $449.6 \pm 6.05$ \\
\bottomrule
\end{tabular}
\end{table}

Across the 100 individual pairwise judgments, the Coral-generated design was preferred in 70 cases, the baseline in 26 cases, and 4 comparisons resulted in ties, as summarized in Table~\ref{tab:pairwise_results}.

\begin{table}[ht!]
\centering
\caption{Win/loss/tie distribution across 100 pairwise judgments.}
\label{tab:pairwise_results}
    \begin{tabular}{@{}ccc@{}}
    \toprule
    \textbf{Coral wins} & \textbf{Baseline wins} & \textbf{Ties} \\
    \midrule
    70 & 26 & 4 \\
    \bottomrule
    \end{tabular}
\end{table}

Overall, the evaluation favored the Coral-generated designs, while the pair-level results indicate that the benefit of redesign varies across individual pages. In particular, some baseline pages remained consistently preferred, suggesting that certain redesign decisions may remove useful visual or progression cues. These results support reviewing proposed changes on a page-by-page basis rather than applying them uniformly across the complete flow.

\section{Limitations}

Our evaluation focuses on LLM-based visual assessment of interface quality and does not directly measure behavioral outcomes such as completion rate, abandonment, or time on task. Future work could complement this analysis with user studies or live experimentation, as well as broader evaluations across additional user flows and evaluator models.

Coral currently relies on captured page states and generates recommendations at the page level. Extending the system to incorporate continuously updated page context and to reason more explicitly about coherence across the full user journey are natural directions for future work.

\section{Conclusions}

We presented Coral, an agent-driven system that connects user-journey telemetry with interface analysis and candidate UI redesigns. By combining telemetry capture, page-state representations, tool-based language-model analysis, and multimodal wireframe generation, Coral provides a unified workflow for identifying potential user-flow bottlenecks and producing evidence-conditioned interface recommendations with minimal application-specific instrumentation.

Our evaluation shows that Coral-generated redesigns received higher aggregate scores than the corresponding baseline pages under the LLM-as-a-Judge assessment, although the results varied across individual screens. Informal feedback from practitioners who reviewed the generated wireframes was also generally positive. Overall, the results indicate that Coral can generate promising UI redesigns, although page-level review and their impact on actual user behavior still require further validation.

\paragraph{Future directions.} Future work could complement the current evaluation with systematic human studies and live A/B testing to measure actual user behavior and conversion impact. Other natural extensions include journey-level optimization that considers coherence across multiple pages, adaptation to additional design systems and application domains, and broader telemetry support, including accessibility-related signals such as keyboard navigation and screen-reader interactions.


\bibliographystyle{plainnat}
\bibliography{refs}

\providecommand{\answerYes}{\textbf{Yes}}
\providecommand{\answerNo}{\textbf{No}}
\providecommand{\answerNA}{\textbf{N/A}}
\providecommand{\answerTODO}{\textbf{TODO}}
\providecommand{\justificationTODO}{\textbf{TODO}}

\newpage
\appendix

\section{Appendix: Architecture Diagrams for the Telemetry and Replay pipelines}\label{sec:appendix_a}

\begin{figure}[H]
  \centering
  \includegraphics[width=\textwidth]{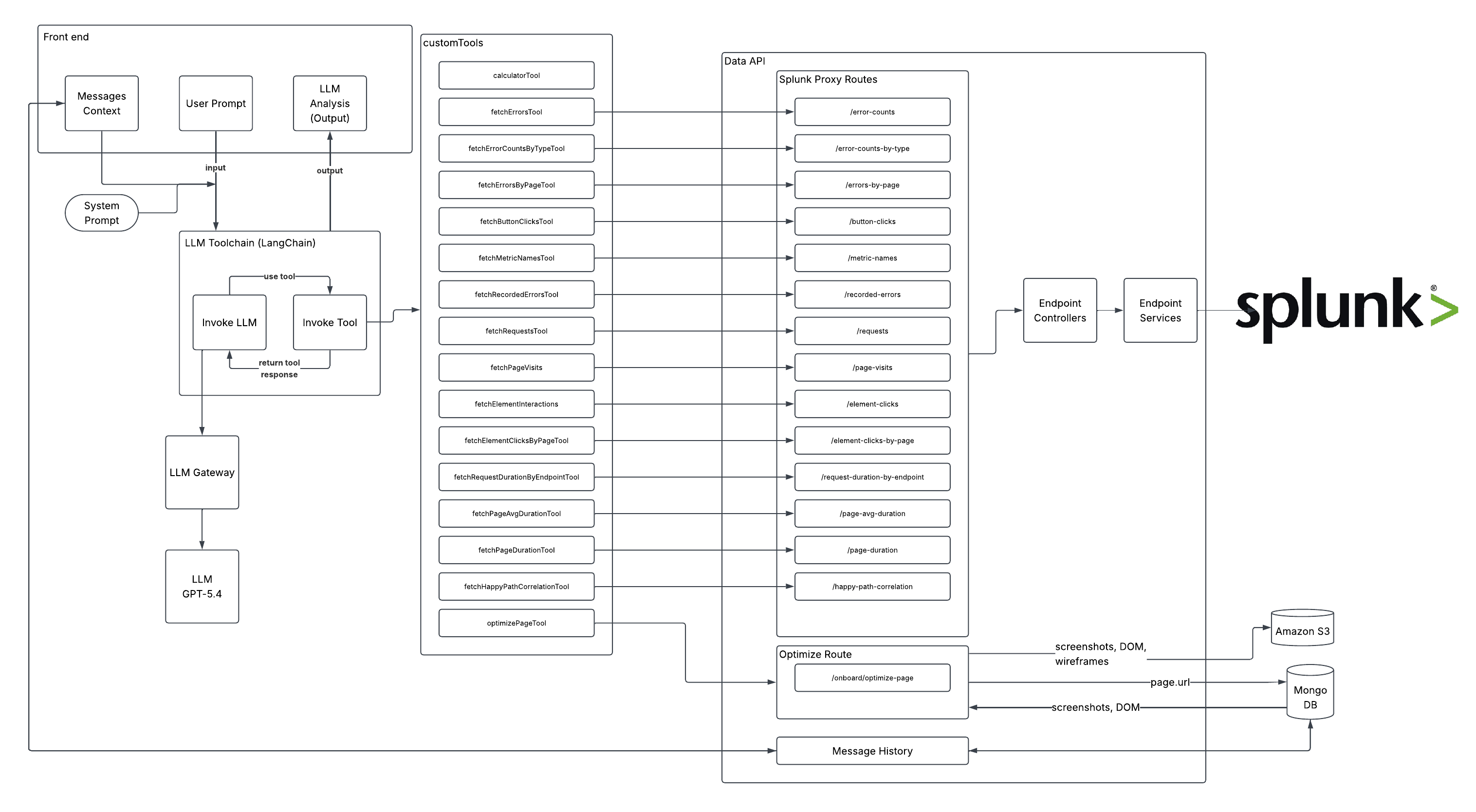}
  \caption{LangChain orchestrator architecture showing the tool-calling framework, custom tools, data API, and storage components.}
  \label{fig:langchain_arch}
\end{figure}

\begin{figure}[H]
  \centering
  \includegraphics[width=\textwidth]{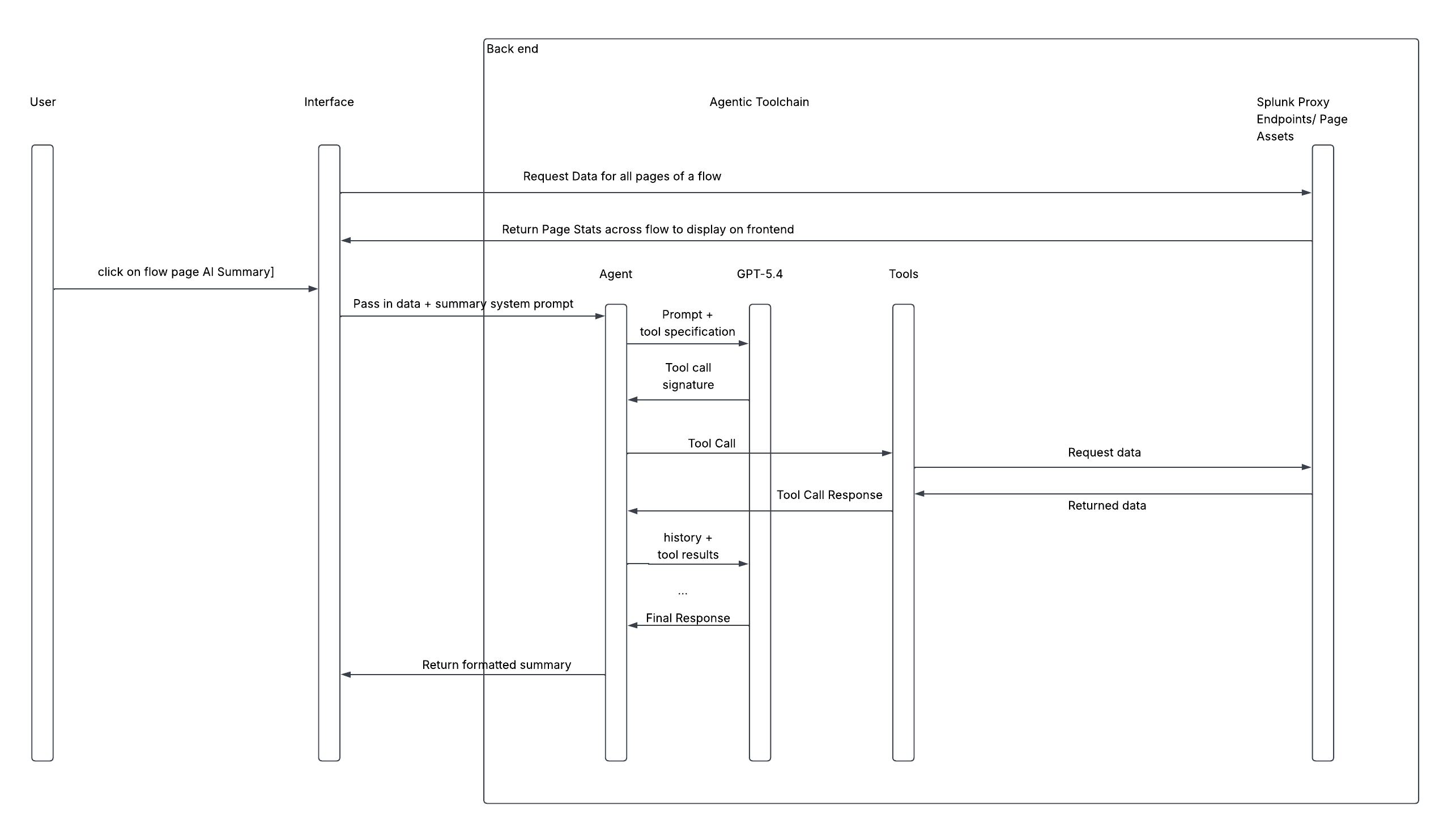}
  \caption{Sequence diagram showing the end-to-end flow from user prompt through the agentic toolchain to final response.}
  \label{fig:sequence_diagram}
\end{figure}

\clearpage


\clearpage

\end{document}